\documentclass[final,5p,times,twocolumn,nopreprintline]{elsarticle}
\pdfoutput=1

\usepackage{amsmath,slashed,booktabs}
\usepackage{graphicx,graphics}
\usepackage{dcolumn}
\usepackage[hyperfootnotes=false]{hyperref}
\usepackage{xspace}
\usepackage{color}
\usepackage{balance}
\usepackage{subcaption}
\usepackage{multirow}
\usepackage{multicol}
\usepackage{cancel}
\usepackage{nicematrix}
\usepackage{adjustbox}
\usepackage{dsfont}

\usepackage{feynmp-auto-mod}

\usepackage{fancyhdr}
\fancypagestyle{firstpage}{%
	
	\lhead{}
	\rhead{\small
	ZU-TH 64/26}
}
\newcommand{\GeV}{\,\text{GeV}}

\renewcommand{\L}{\mathcal{L}}

\renewcommand{\O}{\mathcal{O}}
\newcommand{\tr}{\mathrm{Tr}}
\newcommand{\p}{\partial}
\newcommand{\cptgo}{\mbox{\cancel{CP}-3GO}}
\newcommand{\nn}{\nonumber\\}

\newcommand{\q}{\mathsf{q}}
\newcommand{\msbar}{$\overline{\text{MS}}$}

\NewDocumentCommand{\lwc}{ m m O{} o }{
	L^{\ifblank{#3}{}{#3,}#2 }_{\IfNoValueTF{#4}{#1}{\substack{#1\\#4}}}
}
\NewDocumentCommand{\Op}{ m m O{} o }{
	\O^{\ifblank{#3}{}{#3,}#2 }_{\IfNoValueTF{#4}{#1}{\substack{#1\\#4}}}
}

\newenvironment{myfmf}[1]
{\begin{fmffile}{#1}
\fmfwizard
  }
{
\end{fmffile} 
}

\allowdisplaybreaks[1]

\begin{document}

\renewcommand{\theequation}{\arabic{equation}}

\begin{frontmatter}
 
\title{Low-energy effective field theory below the electroweak scale: \\ one-loop threshold corrections}

\author[PSI,UZH]{David Radic}

\author[PSI,UZH]{Peter Stoffer}

\address[PSI]{PSI Center for Neutron and Muon Sciences, 5232 Villigen PSI, Switzerland}
\address[UZH]{Physik-Institut, Universit\"at Z\"urich, Winterthurerstrasse 190, 8057 Z\"urich, Switzerland}

\begin{abstract}
We compute the one-loop threshold corrections in the low-energy effective field theory below the electroweak scale, up to dimension six in the power counting. These corrections arise when a heavy fermion is integrated out at its mass scale, i.e., they describe the matching of the theories with and without the $b$ quark, $c$ quark, or $\tau$ lepton, respectively. We perform the computation in the algebraically consistent 't~Hooft--Veltman scheme, as well as in naive dimensional regularization with an anticommuting $\gamma_5$ for those contributions that are free of ill-defined $\gamma_5$-odd traces. Our results provide a necessary ingredient for a complete effective-field-theory framework at next-to-leading-logarithmic accuracy.
\end{abstract}

\end{frontmatter}

\begin{myfmf}{diags/diags}

\thispagestyle{firstpage}


\section{Introduction}
\label{sec:Introduction}

The search for physics beyond the Standard Model (SM) relies on a large variety of experiments conducted at vastly different energy scales, ranging, e.g., from indirect searches for $CP$ or lepton-flavor violation at very low energies to direct searches at high-energy colliders such as the LHC. Effective field theories (EFTs) provide a systematic framework to connect the different energy regimes and to describe the effects of heavy physics beyond the SM in a model-independent way. By separating the different scales in the problem, EFTs simplify calculations and allow one to resum large logarithms of scale ratios that would otherwise degrade the convergence of the perturbative expansion. In recent years, considerable progress has been made towards extending the EFT framework consisting of the SMEFT above the electroweak scale~\cite{Buchmuller:1985jz,Grzadkowski:2010es} and the low-energy EFT (LEFT) below it~\cite{Jenkins:2017jig} to full next-to-leading-logarithmic (NLL) accuracy. This includes the calculation of the one-loop matching between SMEFT and LEFT~\cite{Dekens:2019ept} as well as the extension of leading-order running~\cite{Alonso:2013hga,Jenkins:2013wua,Jenkins:2013zja,Aebischer:2017gaw,Jenkins:2017dyc} to the two-loop order~\mbox{\cite{Buras:1989xd,Buras:1991jm,Buras:1992tc,Ciuchini:1993vr,Ciuchini:1993fk,Buchalla:1995vs,Chetyrkin:1997gb,Buras:2000if,Gorbahn:2016uoy,Panico:2018hal,deVries:2019nsu,Bern:2020ikv,Aebischer:2022anv,Fuentes-Martin:2022vvu,Aebischer:2023djt,Jenkins:2023rtg,Jenkins:2023bls,Naterop:2023dek,DiNoi:2023ygk,Fuentes-Martin:2023ljp,Morell:2024aml,Manohar:2024xbh,DiNoi:2024ajj,Born:2024mgz,Naterop:2024cfx,Fuentes-Martin:2024agf,Aebischer:2025hsx,Duhr:2025zqw,Haisch:2025lvd,Zhang:2025ywe,Naterop:2025lzc,Naterop:2025cwg,Haisch:2025vqj,Duhr:2025yor,Banik:2025wpi,Born:2026xkr}}. Much of this work has been implemented into automated tools for running and matching in SMEFT and LEFT~\cite{Celis:2017hod,Aebischer:2018bkb,Fuentes-Martin:2020zaz}. A notable exception are threshold corrections in the LEFT, arising from the decoupling of heavy fermion flavors, in particular the $b$ quark and possibly also the $c$ quark and the $\tau$ lepton, at the respective thresholds. While these corrections are often known to high loop orders for operators generated in the SM, only partial results are available for the generic LEFT including operators describing new physics, mostly in the naive dimensional regularization (NDR) scheme~\cite{Braaten:1990gq,Buras:1991jm,Buras:1993dy,Ciuchini:1993vr,Herrlich:1996vf,Chetyrkin:1997sg,Chetyrkin:2000yt,Schroder:2005hy,Chetyrkin:2005ia,Brod:2010mj,Cerda-Sevilla:2016yzo,Alioli:2017ces,Aebischer:2021raf,Kumar:2024yuu,Mason:2026hko}.

Our aim is to fill an existing gap by computing the complete one-loop threshold corrections up to dimension six in the LEFT power counting, which includes double insertions of dipole operators. We employ two different schemes. On the one hand, we use the algebraically consistent 't~Hooft--Veltman (HV) scheme of Ref.~\cite{Naterop:2023dek}, in which the spurious breaking of chiral symmetry is compensated by finite counterterms, and which was recently used to obtain two-loop renormalization-group equations (RGEs) in the LEFT~\cite{Naterop:2024cfx,Naterop:2025cwg,Naterop:2025lzc}. On the other hand, we also provide the results in NDR for those contributions that are not affected by ill-defined $\gamma_5$-odd traces.

We start in Sect.~\ref{sec:LEFT} by briefly recalling some conventions for the LEFT. In Sect.~\ref{sec:Scheme}, we specify the two regularization and renormalization schemes in more detail, and we describe the setup of our calculation in Sect.~\ref{sec:Calculation}. We discuss selected aspects of our results in Sect.~\ref{sec:Results}, and we illustrate the cancellation of the matching-scale dependence in Sect.~\ref{sec:Cancellation}, before concluding in Sect.~\ref{sec:Conclusions}. The complete one-loop matching results at the three different types of thresholds and in both schemes are provided as supplementary material in electronic form, facilitating their inclusion in existing automated tools.


\section{LEFT}
\label{sec:LEFT}

The LEFT is the EFT based on the $\mathrm{SU}(3)_c \times \mathrm{U}(1)_\mathrm{em}$ gauge symmetry. It is defined by the QCD and QED Lagrangian
\begin{align}
	\label{eq:qcdqed}
	\L_{\rm QCD + QED} &= - \frac14 G_{\mu \nu}^A G^{A \mu \nu} -\frac14 F_{\mu \nu} F^{\mu\nu} \nn
		&\quad + \theta_{\rm QCD} \frac{g^2}{32 \pi^2} G_{\mu \nu}^A \widetilde G^{A \mu \nu} +  \theta_{\rm QED} \frac{e^2}{32 \pi^2} F_{\mu \nu} \widetilde F^{\mu \nu} \nn
		&\quad + \sum_{\psi=u,d,e}\overline \psi \left( i \slashed D - M_\psi P_L - M_\psi^\dagger P_R \right) \psi \, ,
\end{align}
with covariant derivative $D_\mu = \p_\mu + i g T^A G_\mu^A + i e Q A_\mu$, supplemented by the neutrino Lagrangian
\begin{align}
	\L_\nu = \bar\nu_L i \slashed \p \nu_L - \frac{1}{2} \left( \nu_L^T C M_\nu \nu_L + \bar\nu_L M_\nu^\dagger C \bar\nu_L^T \right)
\end{align}
as well as a tower of higher-dimension effective operators,
\begin{align}
	\label{eq:LEFTLagrangian}
	\L_\mathrm{LEFT} = \L_\mathrm{QCD+QED} + \L_{\nu} + \sum_{d\ge5} \sum_i \lwc{i}{(d)} \O_i^{(d)} \, .
\end{align}
In the present work, we consider effects up to dimension six, for which the complete operator basis has been classified in Ref.~\cite{Jenkins:2017jig}, for a generic number of fermions of type $u$, $d$, $e$, and $\nu_L$.\footnote{Note that light right-handed neutrinos can always be treated directly in LEFT by including them as additional flavors $C \bar\nu_R^T$ inside the vector $\nu_L$~\cite{Naterop:2023dek}.} The most relevant instances of the theory contain five quark flavors for energies between the electroweak scale and the scale of the $b$ quark, four quark flavors between the $b$- and $c$-quark thresholds, or just three light quark flavors $u$, $d$, and $s$ at very low energies down to the hadronic scale, in case that the $c$ quark is integrated out. These different variants of the LEFT can be connected at the respective thresholds by a matching calculation. In the present work, we compute all one-loop matching effects up to dimension six that arise from integrating out a heavy down-type quark (the $b$ quark), a heavy up-type quark (the $c$ quark), or a heavy charged lepton (the $\tau$ lepton). To this end, we work at each threshold in a basis in which the tree-level mass matrices take a block-diagonal form,
\begin{align}
	\label{eq:MassMatrices}
	\renewcommand{\arraystretch}{1.5}
	M_d' = \left(\begin{array}{c|c} M_d & \mathbf{0} \\ \hline \mathbf{0} & m_b \end{array}\right) , \quad
	{M_d'}^\dagger = \left(\begin{array}{c|c} M_d^\dagger & \mathbf{0} \\ \hline \mathbf{0} & m_b \end{array}\right) ,
\end{align}
where $M_d'$ denotes the tree-level mass matrix in the theory with $n_d+1$ down-type quark flavors and $M_d$ the mass matrix for $n_d$ flavors. A basis change that renders $m_b$ real is always possible and may involve axial field redefinitions affecting the $\theta$ parameters. Similar notations hold for the cases where a heavy up-type quark with mass $m_c$ or a heavy charged lepton with mass $m_\tau$ is integrated out.


\section{Scheme definitions}
\label{sec:Scheme}

Beyond leading order, the calculations in the LEFT start to depend on the various definitions of the regularization and renormalization scheme. Within dimensional regularization, this concerns the prescription for the treatment of $\gamma_5$ and the Levi-Civita tensor, the precise definition of the basis of both physical and evanescent operators, as well as the subtraction prescription including possible finite counterterms.

We perform our calculations in two different schemes. The first one is NDR with a fully anticommuting $\gamma_5$. We use the LEFT operator definitions of Ref.~\cite{Jenkins:2017jig} with an evanescent sector as defined in Ref.~\cite{Dekens:2019ept}. In particular, we keep generic evanescent-scheme parameters $b_\mathrm{ev}$ and $c_\mathrm{ev}$, which arise in the reduction of four-fermion Dirac structures with three gamma matrices in each Dirac chain. The NDR scheme is plagued by algebraic inconsistencies whenever the $\gamma_5$-odd trace $\tr(\gamma^\mu\gamma^\nu\gamma^\lambda\gamma^\sigma\gamma_5)$ needs to be evaluated. In our matching calculation, this affects the matching onto the $\theta$ parameters, the $CP$-odd three-gluon operator (\cptgo), as well as penguin diagrams with the insertion of semileptonic tensor operators. The last type of problematic traces can be avoided by replacing the semileptonic tensor operators by scalar leptoquark operators via Fierz relations as in Ref.~\cite{Born:2026xkr}. Hence, for our NDR calculation, we remove the semileptonic operators $\Op{eu}{RR}[T][]$, $\Op{ed}{RR}[T][]$, $\Op{\nu e}{LL}[T][]$, $\Op{\nu u}{LL}[T][]$, and $\Op{\nu d}{LL}[T][]$ from the basis ($\Op{\nu edu}{RR}[T][]$ and $\Op{\nu edu}{LL}[T][]$ do not contribute to the matching) and instead we introduce the operators
\begin{align}
	\Op{euue}{RR}[S][prst] &= (\bar e_{Lp} u_{Rr}^\alpha) (\bar u_{Ls}^\alpha e_{Rt}) \, , \nn
	\Op{edde}{RR}[S][prst] &= (\bar e_{Lp} d_{Rr}^\alpha) (\bar d_{Ls}^\alpha e_{Rt}) \, , \nn
	\Op{\nu ee\nu}{LL}[S][prst] &= (\nu_{Lp}^T C e_{Lr}) (\bar e_{Rs} \nu_{Lt}) \, , \nn
	\Op{\nu uu\nu}{LL}[S][prst] &= (\nu_{Lp}^T C u_{Lr}^\alpha) (\bar u_{Rs}^\alpha \nu_{Lt}) \, , \nn
	\Op{\nu dd\nu}{LL}[S][prst] &= (\nu_{Lp}^T C d_{Lr}^\alpha) (\bar d_{Rs}^\alpha \nu_{Lt}) \, ,
\end{align}
which in the one-loop matching do not give rise to closed fermion loops. This simple workaround is not available for the matching of dipole operators onto the $\theta$ terms and the \cptgo. We abstain from giving NDR results for these matching coefficients.

The second scheme that we employ is the HV scheme~\mbox{\cite{tHooft:1972tcz,Breitenlohner:1977hr}}, as worked out for the LEFT in Ref.~\cite{Naterop:2023dek}. It is algebraically fully consistent but comes with the complication of the more involved HV Dirac algebra, an extended evanescent sector, as well as spurious breaking of global chiral symmetry by the regulator, which however can be cured by finite symmetry-restoring counterterms~\cite{Naterop:2023dek}. For this scheme, we adopt all the conventions of Ref.~\cite{Naterop:2023dek}. We note that the tree-level matching does not generate any evanescent contributions. Hence, at one loop, we can safely disregard the finite counterterms that compensate the insertion of evanescent operators. On the other hand, the matching calculation must account for the difference between the finite chiral-symmetry-restoring counter\-terms of the theories above and below the matching threshold.


\section{Calculation}
\label{sec:Calculation}

Up to dimension six, the tree-level matching amounts to trivial identities between the Wilson coefficients in the LEFT above and below each threshold, with external flavor indices simply restricted to the light degrees of freedom: heavy-particle exchange diagrams (e.g., due to double insertions of off-diagonal dipole operators) only start to contribute at dimension 7.

For the one-loop matching, we follow standard practice by employing the background-field method~\cite{Abbott:1980hw,Abbott:1983zw} together with the method of regions~\cite{Beneke:1997zp} in a diagrammatic off-shell calculation of the one-light-particle-irreducible (1LPI) action including wave-function renormalization. After the off-shell matching, the appropriate field redefinitions are performed to remove redundant operators~\cite{Jenkins:2017dyc,Dekens:2019ept,Naterop:2023dek}. We include the dimension-six effects of double insertions of dimension-five operators. Flavor-off-diagonal dipole interactions lead to one-particle-reducible diagrams with heavy tree-level propagators, such as
\begin{equation}
	\label{eq:ExternalLegLoop}
	\begin{gathered}
		\begin{fmfgraph*}(120,50)
			\fmfset{curly_len}{2mm}
			\fmftop{t2,t1,t3,t4} \fmfbottom{b1,b2}
			\fmf{gluon}{t1,v2}
			\fmf{quark,tension=2.1}{b1,v2}
			\fmf{phantom}{b2,v2}
			\fmffreeze
			\fmf{quark,width=0.75mm,tension=2}{v2,v3}
      \fmf{quark,width=0.75mm}{v3,v4}
			\fmf{quark,tension=1.7}{v4,b2}
			\fmf{gluon, right}{v4,v3}
			\fmfv{decor.shape=square, decor.filled=full, decor.size=(2mm)}{v2,v4}
		\end{fmfgraph*} \quad ,
	\end{gathered}
\end{equation}
with a heavy-light loop on an external leg, as well as the corresponding counterterm diagrams and off-diagonal wave-function renormalization factors. A selection of one-particle-irreducible diagrams that contribute to the one-loop matching due to flavor-off-diagonal dipole insertions is shown in Fig. \ref{fig:Diagrams}.
\begin{figure}[t]
  \begin{center}
    \begin{adjustbox}{width=0.425\textwidth}

      \begin{minipage}[t]{4.3cm}
      \begin{fmfgraph*}(100,50)
        \fmfset{curly_len}{2mm}
        \fmftop{t1} \fmfbottom{b1,b2}
        \fmf{photon,tension=1.7}{t1,v}
        \fmf{phantom}{b1,v}
        \fmf{phantom}{v,b2}
        \fmffreeze
        \fmf{quark}{b1,v1}
        \fmf{quark,width=0.75mm}{v1,v}
        \fmf{quark,width=0.75mm}{v,v2}
        \fmf{quark}{v2,b2}
        \fmf{gluon,right=0.4,tension=0}{v1,v2}
        \fmfv{decor.shape=square, decor.filled=full, decor.size=(2mm)}{v1,v2}
      \end{fmfgraph*}
    \end{minipage}

    \begin{minipage}[t]{3.65cm}
      \begin{fmfgraph*}(100,50)
        \fmfset{curly_len}{2mm}
        \fmftop{t1,t2,t3,t4} \fmfbottom{b1,b2}
        \fmf{gluon,tension=1.7}{t3,v}
        \fmf{phantom}{b1,v}
        \fmf{phantom}{v,b2}
        \fmf{quark,tension=1}{v,b2}
        \fmffreeze
        \fmf{quark}{b1,v1}
        \fmf{quark,width=0.75mm}{v1,v}
        \fmf{gluon,right=0.7,tension=0}{v1,v}
        \fmfv{decor.shape=square, decor.filled=full, decor.size=(2mm)}{v1,v}
      \end{fmfgraph*}
    \end{minipage}

    \end{adjustbox}

    \vspace{1cm}

    \begin{adjustbox}{width=0.425\textwidth}

      \begin{minipage}[t]{4.65cm}
      \begin{fmfgraph*}(100,70)
        \fmfset{curly_len}{2mm}
        \fmftop{t1} \fmfbottom{b1,b2}
        \fmf{gluon,tension=2.2}{t1,v}
        \fmf{phantom}{b1,v}
        \fmf{phantom}{v,b2}
        \fmffreeze
        \fmf{quark}{b1,v1}
        \fmf{gluon}{v,v1}
        \fmf{gluon}{v2,v}
        \fmf{quark}{v2,b2}
        \fmf{quark,width=0.75mm,tension=0}{v1,v2}
        \fmfv{decor.shape=square, decor.filled=full, decor.size=(2mm)}{v1,v2}
      \end{fmfgraph*}
    \end{minipage}

    \begin{minipage}[t]{3.3cm}
      \begin{fmfgraph*}(80,70)
        \fmfset{curly_len}{2mm}
        \fmfleft{i2,i1} \fmfright{o2,o1}
        \fmf{quark}{i1,vi1}
        \fmf{quark,tension=0.6}{vi1,vi2}
        \fmf{quark}{vi2,i2}
        \fmf{quark}{o2,vo2}
        \fmf{quark,tension=0.6,width=0.75mm}{vo2,vo1}
        \fmf{quark}{vo1,o1}
        \fmf{photon,tension=0.3}{vi1,vo1}
        \fmf{gluon,tension=0.3}{vi2,vo2}
        \fmffreeze
        \fmfv{decor.shape=square, decor.filled=full, decor.size=(2mm)}{vo1,vo2}
      \end{fmfgraph*}
    \end{minipage}

    \end{adjustbox}

  \end{center}
  \caption{Illustrative examples of one-particle-irreducible diagrams contributing to the matching that are induced by flavor-off-diagonal dipole insertions. Thick lines denote the heavy field, and filled squares the dipole insertions.}
  \label{fig:Diagrams}
\end{figure}
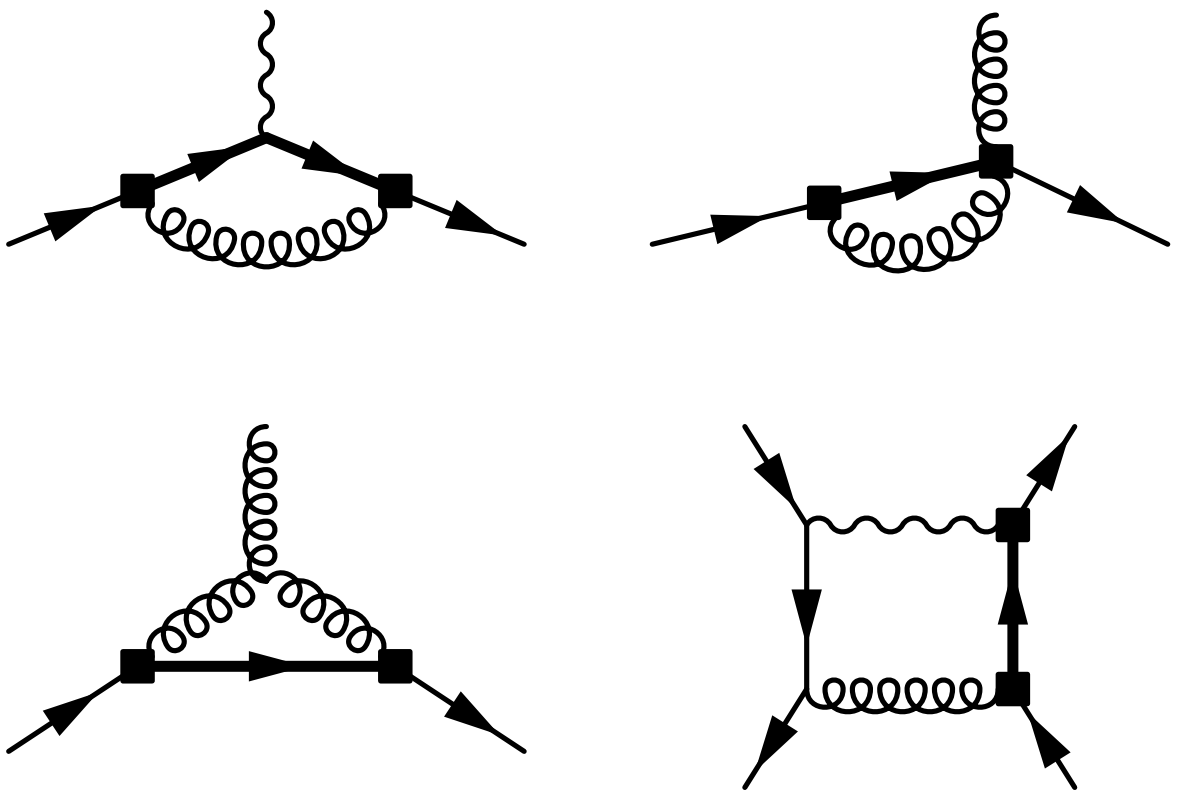

Our computational setup makes use of two completely independent in-house pipelines. Diagrams are generated with \texttt{qgraf}~\cite{Nogueira:1991ex} and evaluated with \texttt{Mathematica} and \texttt{FORM} routines~\cite{Vermaseren:2000nd,Ruijl:2017dtg,Davies:2026cci}. The full one-loop calculation is computationally inexpensive and runs in a couple of minutes on a laptop.

We perform several consistency checks on the results of the calculation. E.g., the $1/\varepsilon$ singularities of the hard-region contributions explicitly cancel against the difference between the UV counterterms of the LEFT above and below the matching scale~\cite{Jenkins:2017dyc}. Similarly, in the HV scheme, all finite contributions that violate chiral symmetry (in the spurion sense) cancel against the difference of the finite symmetry-restoring counterterms in the LEFT above and below the matching scale~\cite{Naterop:2023dek}.

The heavy--light entries of the finite chiral-symmetry-restoring counterterm $\delta_{\chi}M_d$ for the mass matrix $M_d$ in the HV scheme introduce a heavy--light mixing, which is accounted for by counterterm insertions on external legs of one-particle-reducible diagrams. Alternatively, one can remove the heavy--light mixing beforehand by applying a chiral rotation,
\begin{equation}
  \renewcommand{\arraystretch}{1.5}
  d_{L/R}\mapsto U_{L/R}\,d_{L/R}\,,\quad U_{L/R} \approx \mathds{1} +
  \left(\begin{array}{c|c}\mathbf{0}&-\Theta_{L/R}^{\dagger}\\ \hline \Theta_{L/R}&0\end{array}\right)\,,
\end{equation}
with
\begin{align}
  [\Theta_L]_p&=-\frac{[\delta_{\chi}M_d]_{3p}}{m_b}-\frac{[\delta_{\chi}M_d^{\dagger}\,M_d]_{3p}}{m_b^2}+\mathcal{O}(m_b^{-3})\,,\nonumber\\
  [\Theta_R]_p&=-\frac{[\delta_{\chi}M_d^{\dagger}]_{3p}}{m_b}-\frac{[\delta_{\chi}M_d\,M_d^{\dagger}]_{3p}}{m_b^2}+\mathcal{O}(m_b^{-3})\,,
\end{align}
where $M_d$ on the right-hand side denotes the tree-level mass matrix of light flavors (see Eq.~\eqref{eq:MassMatrices}) and where the implicitly summed flavor indices only run over the light particles. The parameters $\Theta_{L/R}$ are chosen such that the rotation restores the block-diagonal form of the mass matrix at one loop. Since this field redefinition mixes the light flavors with the heavy one, it acts on the entries of the tree-level Wilson coefficients that carry a heavy-flavor index. At the order considered here, it induces a shift in the dipole coefficients,~e.g.,
\begin{align}
  L_{\substack{dG\\pr}}&\mapsto L_{\substack{dG\\pr}}-\frac{1}{m_b}\Bigl([\delta_{\chi}M_d^{\dagger}]_{p3}\,L_{\substack{dG\\3r}}+L_{\substack{dG\\p3}}\,[\delta_{\chi}M_d^{\dagger}]_{3r}\Bigr)\nonumber\\
  &\quad-\frac{1}{m_b^2}\Bigl([M_d^{\dagger}\,\delta_{\chi}M_d]_{p3}\,L_{\substack{dG\\3r}}+L_{\substack{dG\\p3}}\,[\delta_{\chi}M_d\,M_d^{\dagger}]_{3r}\Bigr)\,.
\end{align}
Analogous rotations can be applied for the cases of a heavy up-type quark or a heavy charged lepton. We explicitly checked that both approaches, i.e., including the heavy--light entries of the finite symmetry-restoring counterterms as insertions on external legs and block-diagonalizing the mass matrix at one loop prior to integrating out the heavy field, give the same matching results for the physical coefficients.


\section{Results}
\label{sec:Results}

In the following, we give a brief overview of the one-loop threshold effects that are generated in the LEFT up to dimension six. The complete results, both in the NDR and in the HV scheme, are provided in electronic form as supplementary material, following the conventions of Ref.~\cite{Naterop:2023dek}.

Below and in the supplementary material, we denote the renormalized parameters of the LEFT below the $b$-quark threshold as
\begin{equation}
	\label{eq:bQuarkMatching}
	X_i^r(\mu_b^-) = X_i^r(\mu_b^+) + \Delta_b(X_i) \, , \quad X_i = e, g, \theta_\mathrm{QED}, \theta_\mathrm{QCD}, M_\psi, L_i \, ,
\end{equation}
where $X_i$ stands for gauge couplings, theta parameters, mass matrices, and Wilson coefficients. The first term on the right-hand side is the tree-level matching and is simply given by the same renormalized parameter in the LEFT above the matching threshold (denoted by a renormalization scale $\mu_b^+$ instead of $\mu_b^-$, to distinguish it from the parameter below the threshold), with flavor indices restricted to the light particles that are not integrated out. The second term is the one-loop matching contribution and it is again expressed in terms of the parameters in the LEFT above the threshold. Similarly to Eq.~\eqref{eq:bQuarkMatching}, $\Delta_c$ and $\Delta_\tau$ denote the one-loop matching contributions that arise when integrating out a heavy up-type quark or a heavy lepton, respectively. In the supplementary material, we use the same short-hand matrix-style notation as Ref.~\cite{Naterop:2023dek}, where implicitly summed flavor indices only run over the light flavors that are not integrated out, whereas the heavy flavor is denoted explicitly by an index $3$ or $2$. Wilson coefficients that are not listed in the supplementary material do not receive one-loop matching contributions.

From the renormalizable part of the Lagrangian, threshold corrections are generated by closed fermion loops, contributing to the gauge-boson two- and three-point functions. The effect on the gauge couplings is a purely logarithmic term predicted by the beta function and vanishes if the matching scale is set to the mass of the heavy fermion, e.g.,
\begin{equation}
	\label{eq:CouplingDim4}
	\Delta_b(e) = -\frac{e^3 \q_d^2 N_c}{24 \pi ^2}\log\left(\frac{\mu_b^2}{m_b^2}\right) + \ldots
\end{equation}
for the one-loop contribution to the matching of the QED gauge coupling at the $b$-quark threshold. The corresponding matching contributions to the gauge-boson wave-function renormalization affect the dipole and three-gluon operators due to the normalization convention of Ref.~\cite{Jenkins:2017jig}.  The power corrections to the same vacuum-polarization diagrams lead to finite dimension-six effects, feeding through equation-of-motion operators into the four-fermion sector. This leads to matching contributions to flavor-conserving vector operators, e.g.,
\begin{equation}
	\Delta_b\Big(\lwc{ud}{LL}[V1][prst]\Big) = -\frac{e^4 \q_d^3 \q_u N_c}{60 \pi ^2 m_b^2}\delta_{pr} \delta_{st} + \ldots
\end{equation}
at the $b$-quark threshold. Heavy-fermion triangle diagrams also generate a threshold correction to the $CP$-even three-gluon operator,
\begin{equation}
	\Delta_b\big(\lwc{G}{}[][]\big) = \frac{g^3}{2880 \pi ^2 m_b^2} + \ldots \, .
\end{equation}

At dimension five, single insertions of dipole operators contribute again only through closed heavy-fermion loops. The effect on the gauge-boson two-point function contains a logarithmic piece predicted by the RGE as well as a non-logarithmic contribution, depending on the scheme. E.g., in the NDR scheme with $D$-dimensional dipole operators, we find
\begin{equation}
	\label{eq:CouplingDim5NDR}
	\Delta_b^\text{NDR}(e) = \frac{e^2 \q_d m_b N_c}{4 \pi ^2} \log\left(\frac{\mu_b^2}{m_b^2}\right) \left( \lwc{d\gamma}{}[][33] + \lwc{d\gamma}{\dagger}[][33] \right) + \ldots \, ,
\end{equation}
whereas the HV scheme with four-dimensional physical operators~\cite{Naterop:2023dek} leads in addition to a constant part,
\begin{equation}
	\label{eq:CouplingDim5HV}
	\Delta_b^\text{HV}(e) = \frac{e^2 \q_d m_b N_c}{4 \pi ^2}\left( 1 + \log\left(\frac{\mu_b^2}{m_b^2}\right) \right) \left( \lwc{d\gamma}{}[][33] + \lwc{d\gamma}{\dagger}[][33] \right) + \ldots \, .
\end{equation}

At dimension six, we first discuss insertions of four-fermion operators. In the NDR scheme, in addition to logarithmic terms predicted by the RGE, we find non-logarithmic threshold corrections to many vector four-fermion operators, to dipole operators, as well as to the mass matrices. These corrections are scheme dependent. For instance, for the $b$-quark threshold correction to the coefficient of the up-quark gluonic dipole operator, we find in the NDR scheme
\begin{align}
	\Delta_b^\text{NDR}\Big(\lwc{uG}{}[][pr] \Big) &=  \frac{g \, m_b}{64 \pi ^2 N_c}\log\left(\frac{\mu_b^2}{m_b^2}\right) \lwc{uddu}{RR}[S8][p33r] - \frac{g \, m_b}{32 \pi ^2}\log\left(\frac{\mu_b^2}{m_b^2}\right) \lwc{uddu}{RR}[S1][p33r] \nn
		&\quad - \frac{g \, m_b}{32 \pi ^2 N_c} \lwc{uddu}{LR}[V8][p33r] +\frac{g \, m_b}{16 \pi ^2} \lwc{uddu}{LR}[V1][p33r] + \ldots \, ,
\end{align}
in agreement with Ref.~\cite{Kumar:2024yuu}, whereas the HV result contains no contribution from vector four-fermion operators, but instead an additional non-logarithmic threshold correction from scalar operators,
\begin{align}
	\Delta_b^\text{HV}\Big(\lwc{uG}{}[][pr] \Big) &= \frac{g \, m_b}{64 \pi ^2 N_c}  \left( 1 + \log \left(\frac{\mu_b^2}{m_b^2}\right)\right) \lwc{uddu}{RR}[S8][p33r] \nn
		&\quad - \frac{g \, m_b }{32 \pi ^2}\left(1 + \log \left(\frac{\mu_b^2}{m_b^2}\right)\right) \lwc{uddu}{RR}[S1][p33r] + \ldots \, .
\end{align}
Notably, the HV scheme does not produce any four-fermion matching onto vector-operator coefficients beyond the logarithms dictated by the RGEs, whereas in the NDR scheme an additional non-logarithmic matching contribution arises from penguin diagrams.

The last effect at dimension six is due to double insertion of dipole operators. We consider all effects up to dimension six in the power counting, including power corrections suppressed by light-fermion masses. Contributions to gauge couplings, theta parameters, and three-gluon operators are generated from diagrams with a closed fermion loop and external gauge bosons. The two-point functions also lead to equation-of-motion operators that feed into the four-fermion sector after field redefinition. Double-dipole insertions also give matching contributions to the mass matrices (e.g., in the case of the $b$-quark matching, there is a contribution to the down-type light-quark mass matrix), due to two flavor-changing transitions. Double insertions into off-shell fermion--gauge-boson three-point functions generate matching contributions to both dipole and equation-of-motion operators, which after field redefinitions modify the dipole operators and generate vector four-fermion operators. The double-dipole insertions are the only 1LPI contributions to the fermion four-point functions. Since both flavor-off-diagonal dipole operators need to be inserted on the same fermion chain, again only vector structures can be generated.

For the double-dipole insertions, let us illustrate the cancellation of chiral-symmetry-breaking contributions in the HV scheme using the QED gauge coupling as an example. In addition to the dimension-four and -five contributions in Eqs.~\eqref{eq:CouplingDim4} and~\eqref{eq:CouplingDim5HV}, the double-dipole contribution reads
\begin{align}
	\label{eq:CouplingDoubleDipoleHV}
	\Delta_b^\text{HV}(e) = \ldots &- \frac{e m_b^2 N_c}{24 \pi ^2}  \left( 5 + 6 \log\left(\frac{\mu_b^2}{m_b^2}\right)\right) \bigg( {\lwc{d\gamma}{}[][33]}^2 + {\lwc{d\gamma}{\dagger}[][33]}^2 \bigg) \nn
		& - \frac{e m_b N_c}{12 \pi ^2}  \left( 11 + 6 \log \left(\frac{\mu_b^2}{m_b^2}\right)\right) \nn
		&\qquad \times \left( \left[ \lwc{d\gamma}{} M_d \lwc{d\gamma}{} \right]_{33} + \left[ \lwc{d\gamma}{\dagger} M_d^\dagger \lwc{d\gamma}{\dagger} \right]_{33} \right) \, ,
\end{align}
where the matrix multiplications involve implicit sums over the light flavors only. This result is manifestly chirally symmetric in the spurion sense within the LEFT without the $b$ quark, since the spurion transformations of the dipole-operator coefficient and the mass matrix are~\cite{Naterop:2023dek}
\begin{equation}
	M_d \mapsto U_R M_d U_L^\dagger \, , \quad \lwc{d\gamma}{} \mapsto U_L \lwc{d\gamma}{} U_R^\dagger \, .
\end{equation}
Due to the $b$ quark being in the mass basis, the spurion transformation of the $b$-quark mass is no longer manifest. Restricted to transformations of the light sector, the spurion transformation of a heavy--light Wilson coefficient in the LEFT with the $b$ quark reads, e.g.,
\begin{equation}
	\lwc{d\gamma}{}[][p3] \mapsto [U_L]_{pp'} \lwc{d\gamma}{}[][p'3] \, , \quad \lwc{d\gamma}{}[][3r] \mapsto \lwc{d\gamma}{}[][3r'] [U_R^\dagger]_{r'r} \, ,
\end{equation}
such that the matrix products in Eq.~\eqref{eq:CouplingDoubleDipoleHV} remain chirally invariant. This result is obtained after proper inclusion of the chiral-symmetry-restoring finite counterterms from Ref.~\cite{Naterop:2023dek}. For comparison, in a pure \msbar{} scheme the double-dipole contribution to the gauge coupling would instead read
\begin{align}
	\label{eq:CouplingDoubleDipoleMS}
	\Delta_b^\text{HV,\msbar{}}(e) = \ldots
		& + \frac{e m_b^2 N_c}{4 \pi ^2} \left(1-\log \left(\frac{\mu_b^2}{m_b^2}\right)\right) \left( {\lwc{d\gamma}{}[][33]}^2 + {\lwc{d\gamma}{\dagger}[][33]}^2 \right) \nn
		& - \frac{e m_b N_c}{4 \pi ^2} \left( 3 + 2 \log \left(\frac{\mu_b ^2}{m_b^2}\right) \right) \nn
			&\qquad \times \left( \left[ \lwc{d\gamma}{} M_d \lwc{d\gamma}{} \right]_{33} + \left[ \lwc{d\gamma}{\dagger} M_d^\dagger \lwc{d\gamma}{\dagger} \right]_{33} \right) \nn
		& + \frac{e N_c}{6 \pi ^2} \left( \left[ \lwc{d\gamma}{} M_d M_d^\dagger \lwc{d\gamma}{} \right]_{33} + \left[ \lwc{d\gamma}{\dagger} M_d M_d^\dagger \lwc{d\gamma}{\dagger} \right]_{33} \right) \nn
		& + \frac{e N_c}{6 \pi ^2} \left( \left[ \lwc{d\gamma}{} M_d^\dagger M_d \lwc{d\gamma}{} \right]_{33} + \left[ \lwc{d\gamma}{\dagger} M_d^\dagger M_d \lwc{d\gamma}{\dagger} \right]_{33} \right) \nn
		& - \frac{e N_c}{6 \pi ^2} \left( \left[ \lwc{d\gamma}{} M_d M_d \lwc{d\gamma}{} \right]_{33} + \left[ \lwc{d\gamma}{\dagger} M_d^\dagger M_d^\dagger \lwc{d\gamma}{\dagger} \right]_{33} \right) \nn
		& + \frac{e N_c}{12 \pi ^2} \left( \left[ \lwc{d\gamma}{} M_d^\dagger M_d^\dagger \lwc{d\gamma}{} \right]_{33} + \left[ \lwc{d\gamma}{\dagger} M_d M_d \lwc{d\gamma}{\dagger} \right]_{33} \right) \nn
		& + \frac{e m_b N_c}{4 \pi ^2} \left( \left[ \lwc{d\gamma}{} M_d^\dagger \lwc{d\gamma}{} \right]_{33} + \left[ \lwc{d\gamma}{\dagger} M_d \lwc{d\gamma}{\dagger} \right]_{33} \right) \nn
		& + \frac{e m_b^2 N_c}{4 \pi ^2} \left( \left[ \lwc{d\gamma}{} \lwc{d\gamma}{} \right]_{33} + \left[ \lwc{d\gamma}{\dagger} \lwc{d\gamma}{\dagger} \right]_{33} \right) \, ,
\end{align}
which contains many terms that break spurion chiral symmetry. The apparently chirally symmetric contributions in the first two lines also change by non-logarithmic terms, but those shifts are in fact chiral-symmetry-breaking effects in the LEFT above the threshold. Their symmetry-breaking nature is not manifest due to the $b$ quark being in the mass basis.

In the HV scheme, where all higher-dimension physical operators are defined with Lorentz indices running only over four space-time dimensions~\cite{Naterop:2023dek}, we observe that the gauge couplings and theta parameters obey holomorphy~\cite{Alonso:2014rga,Jenkins:2017dyc}. Writing them in terms of the linear combinations
\begin{equation}
	\tau_\mathrm{QED} = i \frac{4\pi}{e^2} + \frac{\theta_\mathrm{QED}}{2\pi} \, , \quad \tau_\mathrm{QCD} = i \frac{4\pi}{g^2} + \frac{\theta_\mathrm{QCD}}{2\pi} \, ,
\end{equation}
we find the matching contributions
\begin{align}
	\Delta_b^\text{HV}(\tau_\mathrm{QED}) &= \frac{i N_c q_d^2}{3 \pi}\log\left(\frac{\mu_b ^2}{m_b^2}\right)  - \frac{4 i m_b N_c q_d}{\pi  e} \left( 1 + \log \left(\frac{\mu_b^2}{m_b^2}\right)\right) \lwc{d\gamma}{}[][33] \nn
		&\quad + \frac{4 i m_b N_c}{3 \pi  e^2} \left(11 + 6 \log \left(\frac{\mu_b^2}{m_b^2}\right)\right) \left[\lwc{d\gamma}{} M_d \lwc{d\gamma}{}\right]_{33} \nn
		&\quad + \frac{2 i m_b^2 N_c}{3 \pi  e^2} \left( 5 + 6 \log \left(\frac{\mu_b^2}{m_b^2}\right)\right) {\lwc{d\gamma}{}[][33]}^2 \, , \\
	\Delta_b^\text{HV}(\tau_\mathrm{QCD}) &= \frac{i}{6 \pi} \log\left(\frac{\mu_b^2}{m_b^2}\right) - \frac{2 i m_b}{\pi g} \left( 1 + \log\left(\frac{\mu_b^2}{m_b^2}\right)\right] \lwc{dG}{}[][33] \nn
		&\quad + \frac{2 i m_b}{3 \pi  g^2} \left( 11 + 6 \log\left(\frac{\mu_b^2}{m_b^2}\right)\right) \left[ \lwc{dG}{} M_d \lwc{dG}{} \right]_{33} \nn
		&\quad + \frac{i m_b^2}{3 \pi  g^2} \left( 5 + 6 \log\left(\frac{\mu_b^2}{m_b^2}\right) \right) {\lwc{dG}{}[][33]}^2 \, ,
\end{align}
which only depend on the self-dual dipole-operator coefficients $\lwc{d\gamma}{}$, $\lwc{dG}{}$, but not on the anti-self-dual coefficients $\lwc{d\gamma}{\dagger}$, $\lwc{dG}{\dagger}$. Holomorphy also holds for the self-dual combination of three-gluon-operator coefficients,
\begin{align}
	\Delta_b^\text{HV}(\lwc{G}{} + i \lwc{\widetilde G}{}) &= \frac{g^3}{2880 \pi ^2 m_b^2} - \frac{g^2}{48 \pi ^2 m_b} \lwc{dG}{}[][33] + \frac{g }{12 \pi ^2} {\lwc{dG}{}[][33]}^2 \nn
		&\quad  - \frac{g^2}{16 \pi ^2}  (\lwc{G}{} + i \lwc{\widetilde G}{}) \log\left(\frac{\mu_b^2}{m_b^2}\right) \, .
\end{align}

Our calculation can be compared with partial results scattered throughout the literature. Automated tools that include the entire LEFT basis, such as \texttt{DsixTools}~\cite{Fuentes-Martin:2020zaz,Celis:2017hod} and \texttt{wilson}~\cite{Aebischer:2018bkb} do not yet include one-loop threshold matching in the LEFT. For the SM sector, threshold corrections have been known for a long time~\cite{Buras:1991jm,Buras:1993dy,Ciuchini:1993vr}, often also to higher perturbative orders~\cite{Herrlich:1996vf,Chetyrkin:1997sg,Chetyrkin:2000yt,Schroder:2005hy,Chetyrkin:2005ia,Brod:2010mj,Cerda-Sevilla:2016yzo}. The $\Delta F = 1$ sector has been studied in detail in Ref.~\cite{Aebischer:2021raf} within NDR. Detailed analyses also exist for the sector relevant to EDMs, however often employing only the NDR scheme~\cite{Alioli:2017ces,Kumar:2024yuu}. The single-dipole matching onto the \cptgo{} goes back to Ref.~\cite{Braaten:1990gq}.

To the best of our knowledge, many of our results are new, such as the matching in the algebraically consistent and chirally symmetric HV scheme of Ref.~\cite{Naterop:2023dek}, but also the double-dipole insertions in the NDR scheme.

\section{Cancellation of the matching-scale dependence}
\label{sec:Cancellation}

As an illustration of the impact of NLL corrections compared to leading-logarithmic (LL) accuracy, we numerically evaluate the QCD mixing of the scalar four-quark-operator coefficient $\lwc{\\[-0.75mm]uddu}{RR}[S1][1331]$ into the up-quark dipole-operator coefficient $\lwc{\\[-1.25mm]uG}{}[][11]$. We assume $\Op{\\[-0.75mm]uddu}{RR}[S1][1331]$ to be the only operator generated at the weak scale $\mu=M_Z$. Neglecting QED effects and double-dipole insertions, we show the LL and NLL running of the dipole-operator coefficient $\lwc{\\[-1.25mm]uG}{}[][11]$ in Fig.~\ref{fig:Running}, which is generated through mixing of the four-quark operator. The LL curve includes the one-loop LEFT RGE and tree-level matching at the $b$-quark threshold, whereas for the NLL curve, we use the two-loop RGE in the HV scheme~\cite{Naterop:2024cfx,Naterop:2025cwg} together with the one-loop threshold corrections. As input values, we use $\alpha_s(M_Z) = 0.1180$ as well as $\bar m_b(\bar m_b) = 4.186\GeV$ in the \msbar{} scheme~\cite{ParticleDataGroup:2026mpi}, which at NLL we convert into the HV scheme by taking into account the finite renormalization~\cite{Naterop:2023dek}
\begin{equation}
	m_b^\mathrm{HV}(\mu) = \bar m_b(\mu) \left( 1 - \frac{\alpha_s(\mu) C_F}{\pi} \right) \, ,
\end{equation}
leading to $m_b^\mathrm{HV}(m_b^\mathrm{HV}) = 3.838\GeV$. The central curves use a matching scale $\mu_b^0 = \bar m_b(\bar m_b)$ at LL and $\mu_b^0 = m_b^\mathrm{HV}(m_b^\mathrm{HV})$ at NLL. Below the matching scale, we generate an uncertainty band as the envelope resulting from variations of the matching scale in the range $\mu_b \in [\mu_b^0/2, 2\mu_b^0]$.
As illustrated in Fig.~\ref{fig:ScaleDependence}, we observe a clear reduction of the matching-scale dependence: the LL result below the matching scale
\begin{equation}
	\lwc{uG}{}[][11]\big(\mu_b^0\big) / \lwc{uddu}{RR}[S1][1331]\big(M_Z\big) \Big|_\mathrm{LL} = -0.155_{-0.069}^{+0.050}\GeV
\end{equation}
changes to
\begin{equation}
	\lwc{uG}{}[][11]\big(\mu_b^0\big) / \lwc{uddu}{RR}[S1][1331]\big(M_Z\big) \Big|_\mathrm{NLL} = -0.212_{-0.006}^{+0.022}\GeV \, .
\end{equation}
While similar effects can be observed in many other Wilson coefficients, we note that the dimension-six power corrections that are included in our results only start with the one-loop matching. In particular, an RGE up-mixing is excluded by power counting. Therefore, these effects are completely missed if heavy flavors are decoupled at tree level.

\begin{figure}[t]
	\scalebox{0.8}{\input{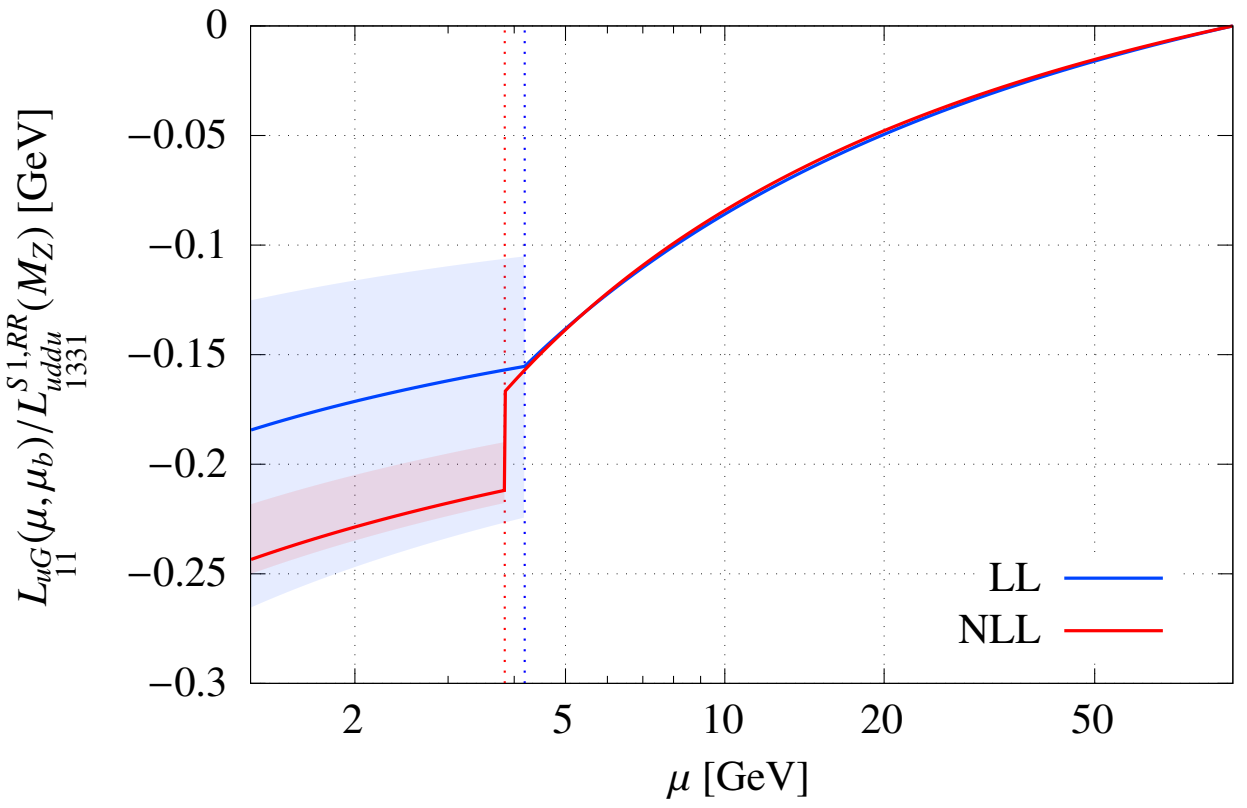}}
	\caption{QCD running and matching at the $b$-quark threshold for the dipole-operator coefficient $\lwc{\\[-0.75mm]uG}{}[][11]$, generated by $\lwc{\\[-0.75mm]uddu}{RR}[S1][1331]$ at $\mu=M_Z$. The dotted vertical lines show the central matching point $\mu_b^0 = m_b(m_b)$ at LL and NLL in the HV scheme. The error bands show an envelope for the four-flavor coefficient over $\mu_b \in [\mu_b^0/2, 2\mu_b^0]$.}
	\label{fig:Running}
\end{figure}
\suppressfloats[t]

\begin{figure}[t]
	\scalebox{0.8}{\input{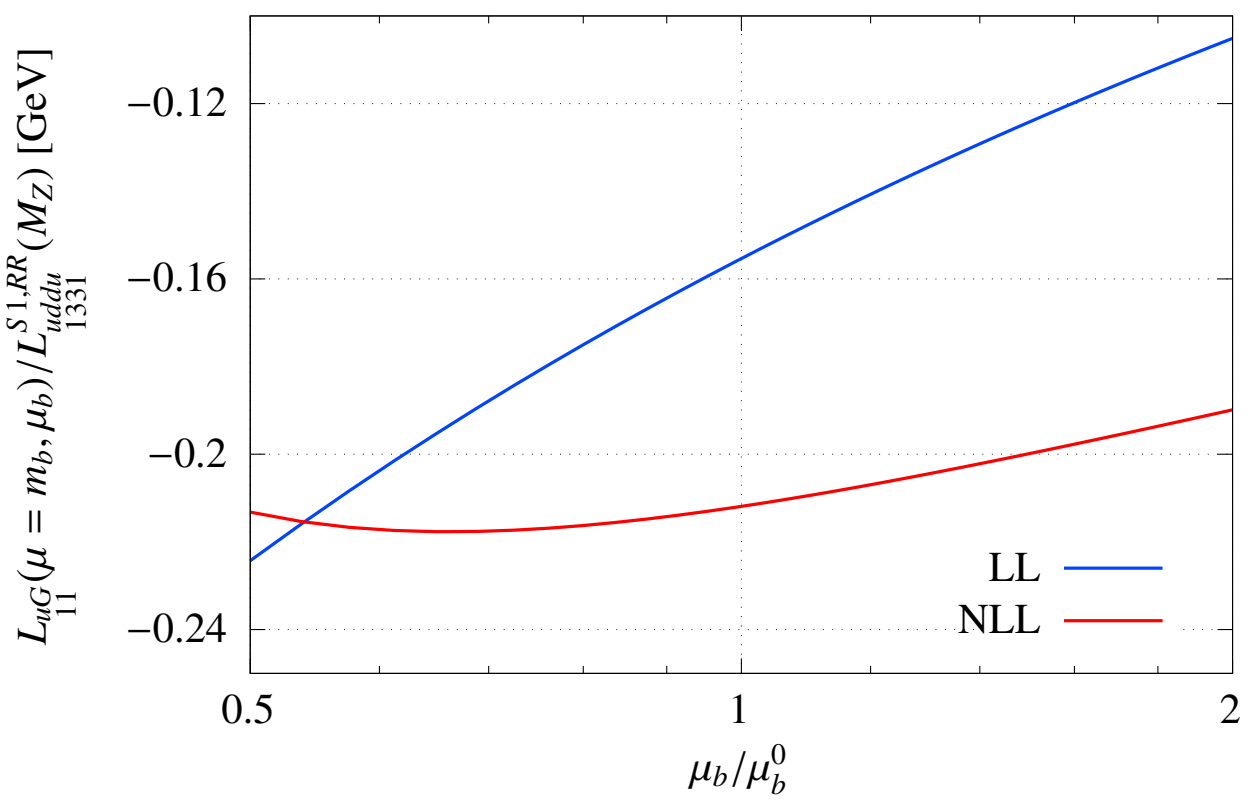}}
	\caption{Matching-scale dependence at the $b$-quark threshold for the dipole-operator coefficient $\lwc{uG}{}[][11]$, generated by $\lwc{uddu}{RR}[S1][1331]$ at $\mu=M_Z$.}
	\label{fig:ScaleDependence}
\end{figure}


\section{Conclusions}
\label{sec:Conclusions}

We have presented the complete one-loop threshold corrections in the LEFT up to dimension six in the power counting. These matching contributions need to be taken into account in analyses at NLL accuracy when decoupling heavy flavors in the LEFT, in particular the $b$ quark. We also provide the analogous threshold corrections at the $\tau$-lepton and $c$-quark thresholds. The complete results are provided in the HV scheme that corrects for spurious chiral-symmetry-breaking effects~\cite{Naterop:2023dek}. In addition, we have computed the results in the NDR scheme, where we traded the semileptonic tensor operators for Fierz-equivalent scalar leptoquark operators to avoid ill-defined $\gamma_5$-odd traces in penguin diagrams. We abstain from providing NDR results for the $\theta$ terms and the $CP$-odd three-gluon operator, where the shortcomings of NDR are not easily remedied.

Our results include (perturbative) power corrections up to dimension six, e.g., we include all effects that scale as $1/v^2$ in the LEFT power counting above the $b$-quark threshold and we provide the matching conditions for the coefficients of all operators up to dimension six below the threshold. In particular, we retain light-fermion mass matrices in a generic basis. There are further power corrections that we neglect and that can be phenomenologically relevant: first, perturbative matching contributions to operators beyond dimension six in the LEFT below the threshold can be important, as they are suppressed not by inverse powers of the electroweak scale $\mu/v$, but only by $\mu/m_b$ (or $\mu/m_\tau$ or $\mu/m_c$, respectively), with $\mu$ the typical scale of a low-energy process or a light mass. As is well known, a perturbative matching at the charm threshold may be insufficient due to non-perturbative effects, which lead to further power corrections suppressed only by powers of $\Lambda_\mathrm{QCD} / m_c$. Hence, non-perturbative input from lattice QCD with four dynamical flavors would be preferred in this case. Besides non-perturbative corrections, the matching at the charm threshold also suffers from large perturbative QCD corrections due to the relatively large value of $\alpha_s$.

Our results should be included in automated tools used for phenomenological analyses in the LEFT, where currently often tree-level decoupling is employed. This is in contrast to the SM sector, where threshold corrections are known to much higher loop orders. The computed threshold corrections are an ingredient for a complete SMEFT and LEFT framework at NLL accuracy, connecting models for heavy new physics to low energies. At the hadronic scale, the matching of the LEFT to non-perturbative schemes~\cite{Bhattacharya:2015rsa,Cirigliano:2020msr,Mereghetti:2021nkt,Buhler:2023gsg,Crosas:2023anw} amenable to lattice computations is already available, using the same HV scheme as the present work~\cite{Crosas:2026ofx}.

\section*{Declaration of generative AI use}

During the preparation of this work the authors used Claude Opus 5.5 (Anthropic) for a cross-check of the numerical solution of the running as well as for minor code improvements. They also let Claude compute the analytic matching of a few sample Wilson coefficients. The authors were quite shocked to see that Claude was able to obtain the NDR results essentially without any guidance at all, and they were only mildly relieved by the fact that Claude made mistakes in the HV calculation.
The authors performed all calculations independently and take full responsibility for the content of the article.

\section*{Acknowledgments}

We thank Adrian Signer for useful discussions and Gaukhar Yesmurzayeva and Paul Wahlen for collaboration at a very early stage of the project. Financial support by the Swiss National Science Foundation (Project Nos.~PCEFP2\_194272 and 10006722) is gratefully acknowledged.


\appendix


\end{myfmf}

\bibliographystyle{apsrev4-1_mod}
\balance
\biboptions{sort&compress}
\bibliography{Literature}

\end{document}